\documentclass[11pt]{article}

\usepackage[T1]{fontenc}
\usepackage[utf8]{inputenc}
\usepackage{mathptmx}
\usepackage[scaled=0.92]{helvet}

\usepackage[safe]{tipa}
\usepackage[margin=1in]{geometry}
\usepackage{amsmath,amssymb}
\usepackage{booktabs}
\usepackage{graphicx}
\usepackage{adjustbox}
\usepackage[numbers,square,sort&compress]{natbib}
\usepackage[hidelinks]{hyperref}
\usepackage{xurl}
\usepackage[font=small,labelfont=bf]{caption}
\usepackage{microtype}
\usepackage{fancyhdr}
\usepackage{titlesec}

\titleformat{\section}{\normalfont\large\bfseries}{\thesection}{1em}{}
\titleformat{\subsection}{\normalfont\normalsize\bfseries}{\thesubsection}{1em}{}
\newcommand{\sdp}{\sigma_{\mathrm{dp}}}
\newcommand{\Fig}[1]{Fig.~\ref{#1}}

\title{\vspace{-1.2em}\rule{\linewidth}{1.5pt}\\[0.6em]
\textbf{How Much Data Does Uzbek Speech Synthesis Need?\\ Fine-Tuning F5-TTS Versus Training VITS}\\[0.3em]
\rule{\linewidth}{0.6pt}}

\author{%
\begin{tabular}[t]{c}
\textbf{Ilyos Khujayarov}\thanks{Both authors are corresponding authors.}\\
Dept.\ of Robotics and Intelligent Systems\\
Tashkent University of Information\\ Technologies named after\\ Muhammad al-Khwarizmi\\
Tashkent, Uzbekistan\\
\texttt{i.khujayorov@tuit.uz}
\end{tabular}
\hspace{1.5em}
\begin{tabular}[t]{c}
\textbf{Mannon Ochilov}\footnotemark[1]\\
Dept.\ of Robotics and Intelligent Systems\\
Tashkent University of Information\\ Technologies named after\\ Muhammad al-Khwarizmi\\
Tashkent, Uzbekistan\\
\texttt{ochilov.mannon@tuit.uz}
\end{tabular}}

\date{}

\begin{document}
\maketitle
\thispagestyle{fancy}

\begin{abstract}
Uzbek has open speech corpora, but little is known about how much single-speaker data a modern text-to-speech (TTS) system requires. Fine-tuning the pre-trained flow-matching model F5-TTS is compared with training VITS from scratch on nested 1--30-hour subsets of the FeruzaSpeech corpus under an identical update budget, with intelligibility measured by an Uzbek speech recognizer on 200 held-out sentences. With one hour of speech, averaged over three random subsets, fine-tuned F5-TTS reaches a character error rate (CER) of 1.96\% and a word error rate (WER) of 8.24\%, against 1.44\% and 7.16\% with 30 hours. VITS requires at least 2.5 hours and remains significantly less intelligible at every size, by 2.3 to 7.1 WER points, although it synthesizes 19 times faster. F5-TTS at every size and VITS at 30 hours outperform the public MMS-TTS model. The default silence trimming of a widely used TTS toolkit is shown to truncate sentences at long pauses, inflating one CER from 2.40\% to 28.62\%. A letter-level error analysis and the implications of the 2026 Uzbek alphabet reform are also presented. In a listening test, 19 native speakers rated the three systems as equally natural (MOS 3.62--3.78; recordings 4.08). The focus is empirical and practical.
\end{abstract}


\section{Introduction}

Uzbek is a Turkic language with more than 30 million speakers and the state language of Uzbekistan. Speech synthesis is needed wherever information has to reach people by voice: in telephone and call-center services of banks, operators and public agencies, in screen readers for blind and visually impaired users, in navigation and education. Uzbek speech technology, however, has developed mainly for recognition. The available corpora, crowd-sourced recordings in Common Voice \citep{ardila2020}, the 105-hour Uzbek Speech Corpus \citep{musaev2021} and the 60-hour single-speaker read-speech corpus FeruzaSpeech \citep{povey2024}, were built for speech recognition, and the only publicly available Uzbek synthesis model, MMS-TTS \citep{pratap2024}, was trained on religious recordings, expects Cyrillic input, generates 16\,kHz audio and, like the large pre-trained models discussed below, is licensed for non-commercial use only. An organization that needs an Uzbek voice of its own therefore has to record a speaker and train a model.

Recording is the dominant cost of a new voice. A professional speaker has to read for many hours in studio conditions, and every recording has to be checked against its transcript; widely used single-speaker corpora such as LJSpeech contain about 24 hours \citep{ito2017}. Whether Uzbek needs this much, or whether one or two hours suffice, largely determines the cost and duration of such a project, yet no published study answers the question for Uzbek. The answer depends on the modelling route. The first route trains a compact end-to-end model such as VITS \citep{kim2021} from scratch on the target speaker. It needs no external data, synthesizes quickly and is the basis of MMS-TTS, but it learns pronunciation and acoustics only from the target corpus. The second adapts a large model pre-trained on tens of thousands of hours of other languages, such as the flow-matching \citep{lipman2023} model F5-TTS \citep{chen2024f5}. F5-TTS was pre-trained on Chinese and English only, which lack, for example, the uvular consonants of Uzbek written \emph{q}, \emph{g‘} and \emph{x}, and it is slower at inference. How much of its pre-trained knowledge transfers to a language absent from pre-training, and how much target data this saves, has rarely been quantified. Earlier studies of data efficiency in TTS \citep{chung2019,latorre2019,xu2020} focused on English or on autoregressive models; for Turkic languages, published systems such as KazakhTTS \citep{mussakhojayeva2021,mussakhojayeva2022} report results for a single, large training set. The two routes also differ in the computation they demand for training and for synthesis, which matters to developers who, as is common in low-resource settings, have a single GPU.

Two further circumstances make the question timely for Uzbek. First, a law signed in October 2026 introduces a revised Latin alphabet from April 2027 (Section~\ref{sec:uzbek}). For several years a TTS system will receive text in the old Latin, the new Latin and the Cyrillic script, and developers need to know whether models trained on existing transcripts remain usable. Second, Uzbek lacks the evaluation infrastructure of high-resource languages: there are no established listening-test panels or MOS predictors validated for Uzbek, so intelligibility is usually measured automatically with a speech recognizer. Undetected flaws in such an evaluation pipeline can then decide which system appears better.

This paper therefore addresses four research questions:
\begin{description}
\item[RQ1.] How many hours of single-speaker speech does each route need to reach the intelligibility it attains with 30 hours?
\item[RQ2.] Which route gives more intelligible speech at a given data size, and how do both compare with the public MMS-TTS model?
\item[RQ3.] Do differences in intelligibility translate into differences in perceived naturalness for native listeners?
\item[RQ4.] What do the two routes cost to train and to run, and which Uzbek-specific errors remain?
\end{description}

In earlier work \citep{khujayarov2026} we built a 30-hour Uzbek TTS corpus from FeruzaSpeech and compared a fine-tuned F5-TTS model with VITS at that single size. The present paper extends that comparison into a controlled study and makes the following contributions:
\begin{itemize}
\item \textbf{A controlled data-size study (RQ1, RQ2).} We train both systems on nested subsets of 1 to 30 hours with an identical update budget. One hour is enough for fine-tuned F5-TTS to come within about one WER point of its 30-hour result (CER 1.96\%, WER 8.24\%, confirmed on three random subsets), whereas VITS needs at least 2.5 hours and remains significantly less intelligible at every size, by 2.3 to 7.1 WER points (Section~\ref{sec:datasize}).
\item \textbf{A comparison with the public baseline (RQ2).} F5-TTS at every size and VITS at 30 hours are more intelligible than MMS-TTS, the only publicly available Uzbek model (Section~\ref{sec:main}).
\item \textbf{A listening test with native speakers (RQ3).} In a Latin-square test with 19 native listeners, the three systems are rated equally natural (MOS 3.62--3.78) and below the recordings (4.08): the intelligibility advantage of F5-TTS does not translate into higher naturalness, and the predicted MOS exaggerates the differences between systems (Section~\ref{sec:mos}).
\item \textbf{An evaluation pitfall.} We show that the default silence trimming of a widely used TTS toolkit truncates synthesized sentences at long pauses, inflating one CER from 2.40\% to 28.62\%, and that it explains the apparent instability of VITS reported in an earlier evaluation \citep{khujayarov2026} (Section~\ref{sec:pitfall}).
\item \textbf{A measurement of computational cost (RQ4).} We report GPU time, memory, FLOPs and synthesis speed of both routes and show that an equal number of updates does not mean equal computation: VITS synthesizes 19 times faster, while the one-time pre-training of F5-TTS costs about 190 fine-tuning runs (Section~\ref{sec:cost}).
\item \textbf{A language-specific analysis (RQ4).} We analyse errors on Uzbek-specific letters and proper nouns and show that, because both systems operate on characters, the 2026 alphabet reform can be handled by a deterministic converter in the front-end without retraining (Sections~\ref{sec:uzbek} and~\ref{sec:letters}).
\end{itemize}

The rest of the paper is organized as follows. Section~\ref{sec:related} reviews related work, and Section~\ref{sec:uzbek} describes the features of Uzbek and its orthography that matter for TTS. Sections~\ref{sec:data}--\ref{sec:eval} present the data, the systems and the evaluation protocol. Section~\ref{sec:results} reports the results, Section~\ref{sec:discussion} discusses them and gives practical recommendations, and Section~\ref{sec:conclusion} concludes.

The code, the IDs of the test utterances, the per-utterance metrics and the anonymized listening-test ratings are released at \url{https://github.com/ilyoskaist/uzbek-tts-data-requirements}. The recordings and transcripts are not redistributed, as the terms of use of FeruzaSpeech require; the test set can be rebuilt from an authorized copy of the corpus with the released utterance IDs. No synthesized speech or trained model is released.

\section{Related Work}\label{sec:related}

\subsection{Neural TTS architectures}
Neural TTS evolved from autoregressive acoustic models such as Tacotron~2 \citep{shen2018} to non-autoregressive models such as FastSpeech~2 \citep{ren2021} and fully end-to-end models \citep{tan2021}. Glow-TTS \citep{kim2020} introduced monotonic alignment search, which removes the need for an external aligner. VITS \citep{kim2021} builds on it and combines a conditional variational autoencoder, a normalizing flow, a stochastic duration predictor and a HiFi-GAN generator \citep{kong2020}, trained adversarially from text and waveform pairs; VITS2 \citep{kong2023} and StyleTTS~2 \citep{li2023} improved its naturalness further, and Matcha-TTS \citep{mehta2024} applied conditional flow matching to compact single-speaker models. Large zero-shot models trained on tens of thousands of hours, such as VALL-E \citep{wang2023}, Voicebox \citep{le2023}, E2~TTS \citep{eskimez2024} and F5-TTS \citep{chen2024f5}, clone a voice from a short prompt, and XTTS \citep{casanova2024} extends zero-shot synthesis to 16 languages. F5-TTS is a non-autoregressive diffusion transformer \citep{peebles2023} trained with conditional flow matching on the Chinese--English Emilia corpus \citep{he2024}, and it operates directly on characters without a phonemizer or an explicit duration model.

\subsection{TTS with limited data}
Data efficiency has been studied by reducing the training set of sequence-to-sequence models \citep{latorre2019}, by semi-supervised pre-training \citep{chung2019}, and with dual transformation between ASR and TTS for extremely low-resource settings \citep{xu2020}. Speaker adaptation reduces the data needed for a new voice, either through speaker embeddings learned from speaker verification \citep{jia2018} or by fine-tuning a small set of conditional parameters \citep{chen2021}. Cross-lingual transfer, as in YourTTS \citep{casanova2022} and in meta-learning with articulatory features \citep{lux2022}, extends this to new languages; a systematic review of multilingual data strategies for low-resource TTS is given by \citet{do2021}. MMS \citep{pratap2024} trains separate VITS models for more than 1,000 languages, mostly on religious recordings. For Turkic languages, KazakhTTS \citep{mussakhojayeva2021,mussakhojayeva2022} provided open corpora and models, and transliteration-based multilingual synthesis was explored by \citet{yeshpanov2023}.

\subsection{Uzbek speech technology}
Research on Uzbek speech has concentrated on recognition. The USC corpus \citep{musaev2021} provided the first large open training set, and later work developed deep-learning recognizers \citep{mukhamadiyev2022}, language models for continuous recognition \citep{mukhamadiyev2023b} and a voice assistant for call-center automation \citep{mukhamadiyev2023a}. For synthesis, \citet{abdullaeva2023} trained a Tacotron~2 model with a Parallel WaveGAN vocoder on a 31-hour Uzbek corpus, and MMS \citep{pratap2024} and our earlier work \citep{khujayarov2026} added a public VITS model and a flow-matching system. None of these studies varied the amount of training data, and we are not aware of a comparison of fine-tuning a flow-matching model with training VITS from scratch at matched training budgets for Uzbek or another Turkic language.

\subsection{Evaluating synthetic speech}
Subjective mean opinion score (MOS) tests remain the reference for naturalness, although their design strongly influences the outcome and comparisons across studies are difficult \citep{kirkland2023,lemaguer2024,wagner2019}. Automatic alternatives include intelligibility measured by ASR, speaker similarity of embeddings such as WavLM \citep{chen2022wavlm}, and learned MOS predictors such as NISQA \citep{mittag2021} and UTMOS \citep{saeki2022}, the latter developed in the VoiceMOS challenge \citep{huang2022} mainly on English data. ASR-based metrics depend on the recognizer: a general-purpose model like Whisper \citep{radford2023} can be unreliable for a lower-resource language, and in our earlier work it reached 79\% WER on the Uzbek recordings themselves \citep{khujayarov2026}. Confidence intervals for error rates are obtained by bootstrap resampling of utterances \citep{bisani2004}.

\section{Uzbek: Language and Orthography}\label{sec:uzbek}

Uzbek belongs to the Karluk branch of the Turkic languages. It is agglutinative: grammatical relations are expressed by chains of suffixes, so that a single stem appears in many surface forms and numerals, dates and abbreviations must be verbalized together with case and possessive suffixes (\emph{5-martda} ``on 5 March'' is read \emph{beshinchi martda}). Uzbek has lost the vowel harmony of most Turkic languages, and its Latin orthography is close to phonemic, which is why character-based TTS without a phonemizer is a reasonable choice.

\paragraph{Three writing conventions.} Uzbek has been written in a Latin alphabet since the 1990s, but Cyrillic, used since 1940, remains common in print, signage and the speech of older users. The Latin alphabet of 1995 writes four phonemes with digraphs or modifier letters: \emph{o‘} [o], \emph{g‘} \textipa{[K]}, \emph{sh} \textipa{[S]} and \emph{ch} \textipa{[tS]}, and marks the glottal stop with an apostrophe (\emph{ma’no} ``meaning''). In digital text the modifier letter of \emph{o‘} and \emph{g‘} is written with at least six different characters (\texttt{\textquoteleft}\ \texttt{\textquoteright}\ ‘\ ’\ \textasciigrave\ \textasciiacute), and \emph{sh} is ambiguous where \emph{s} and \emph{h} belong to different morphemes (\emph{Is’hoq}). On 21 October 2026 a law (No.~O’RQ-1184) introduced a revised Latin alphabet of 28 letters, in which these four phonemes are written as \emph{ö}, \emph{ğ}, \emph{ş} and \emph{ç}; \emph{ng} is no longer counted as a letter, and the glottal-stop apostrophe is kept \citep{uzlaw2026}. The law enters into force six months after its publication, in April 2027, and documents issued in the old spelling remain valid \citep{uzlaw2026}; textbooks are to be replaced by 2031 \citep{daryo2026}. For several years, therefore, an Uzbek TTS system will receive text in the old Latin, the new Latin and the Cyrillic script, often mixed within one document.

\paragraph{Orthographic variation in the corpus.} The FeruzaSpeech transcripts follow the 1995 Latin orthography but contain older spellings, for example \emph{erda} and \emph{etishi} where current usage writes \emph{yerda} ``here'' and \emph{yetishi} ``to suffice'', stray Cyrillic and Tajik letters, and inconsistent apostrophes. Our normalizer \citep{khujayarov2026} unifies these variants before training. The reference transcripts of the test set were left unchanged, which affects the error analysis in Section~\ref{sec:letters}.

\begin{figure}[t]
  \centering
  \includegraphics[width=\textwidth]{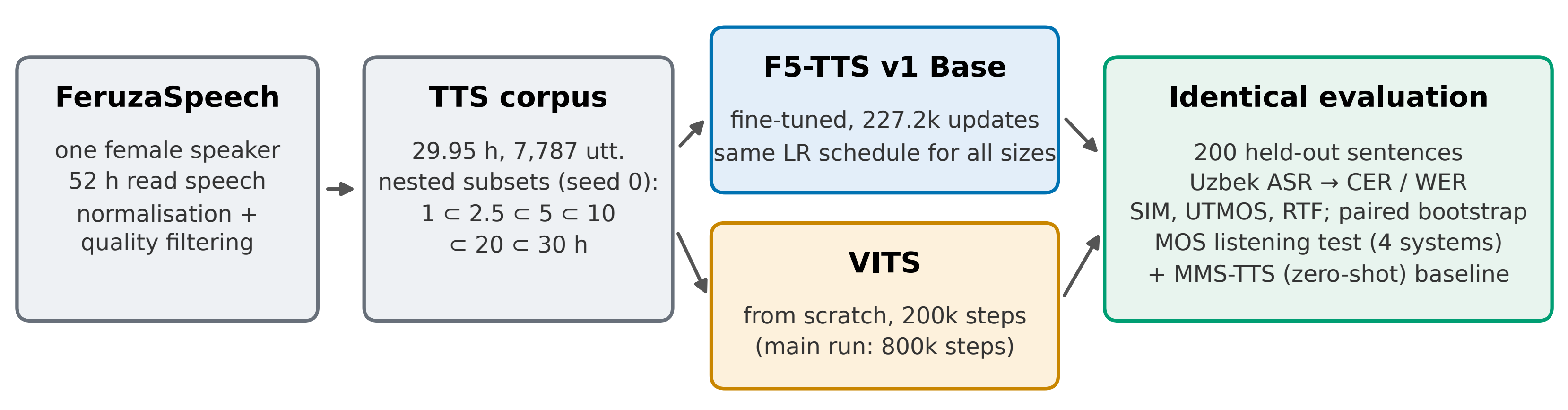}
  \caption{Experimental design. Both systems are trained on the same nested subsets with a fixed update budget and evaluated on the same 200 held-out sentences.}
  \label{fig:design}
\end{figure}

\section{Data}\label{sec:data}

\subsection{Corpus}
We use the training split of FeruzaSpeech \citep{povey2024}: 11,444 utterances (52.09\,h) of literary and news text read by one native female speaker, with Latin-script transcripts. The corpus construction follows our earlier work \citep{khujayarov2026} and is summarized here. Audio is converted to 24\,kHz mono, edge silence is trimmed and clips are peak-normalized. Transcripts are normalized with Uzbek-specific rules: stray Cyrillic and non-Uzbek glyphs are transliterated, the many apostrophe variants are unified into the letters \emph{o‘}, \emph{g‘} and the glottal stop, and numbers, dates, percentages and currency amounts are verbalized with the correct suffixes, a rule-based form of non-standard word normalization \citep{sproat2001,zhang2019}. Utterances longer than 20\,s are set aside, and the remainder is filtered by signal-to-noise ratio ($\geq$20\,dB), speech ratio, speaking rate, transcript length and a flat-top clipping criterion. The highest-ranked clips by SNR are selected up to 30\,h. After removing 20 utterances for validation and the prompt, the training set contains 7,787 utterances (29.95\,h; mean duration 13.8\,s).

\subsection{Test set}
The test set contains 200 utterances of 3--12\,s, sampled (seed 0) from clips that passed all filters but were not selected for training. No test sentence occurs in any training subset.

\subsection{Nested subsets}
To isolate the effect of data size, we draw nested random subsets of 1, 2.5, 5, 10 and 20 hours from the 29.95-hour set (seed 0), so that each smaller subset is contained in every larger one (\Fig{fig:design}). The subsets contain 261, 655, 1,295, 2,595 and 5,209 utterances (1.00, 2.50, 5.00, 10.00 and 20.00\,h). The full set of 7,787 utterances serves as the 30-hour point.

\section{Systems}\label{sec:systems}

\subsection{F5-TTS, fine-tuned}
F5-TTS v1 Base \citep{chen2024f5} is a 22-layer diffusion transformer (1024 dimensions, 16 heads, about 336\,M parameters) that generates 100-bin log-mel spectrograms at 24\,kHz, converted to waveforms by the Vocos vocoder \citep{siuzdak2023}. We start from the public checkpoint and keep its 2,545-symbol character vocabulary; after mapping both Uzbek apostrophes to the ASCII apostrophe, every character of the normalized text is covered. Fine-tuning uses AdamW \citep{loshchilov2019} with a peak learning rate of $10^{-5}$, 1,000 warm-up updates followed by linear decay, frame-based batches of 9,600 mel frames (about 102\,s of audio) and bf16 precision on a single NVIDIA RTX 5090 (32\,GB). Every subset is trained for 227,200 updates with the same schedule; smaller subsets therefore see more epochs. The data-size comparison (Section~\ref{sec:datasize}) uses the checkpoint after 200k updates of every subset, the budget shared with the VITS subsets, whereas the comparison of the final 30-hour systems (Section~\ref{sec:main}) uses the last checkpoint; for the 30-hour model the two checkpoints give a WER of 7.16\% and 7.22\%. Inference uses the exponential-moving-average weights, an Euler solver with 32 function evaluations, classifier-free guidance \citep{ho2022} of 2.0, sway sampling with coefficient $-1$, a fixed seed and one held-out utterance of the speaker (6--9\,s) as the prompt.

\subsection{VITS, trained from scratch}
VITS \citep{kim2021} is trained with Coqui TTS \citep{coqui2021} on lowercased characters without phonemization, because Uzbek Latin orthography is close to phonemic; blank tokens are interleaved and the vocabulary has 34 symbols. Audio is resampled to 22.05\,kHz; the posterior encoder reads 513-bin linear spectrograms and the reconstruction loss uses 80-bin mel spectrograms. The generator has 36.3\,M parameters (29.1\,M are used at inference) and the multi-period and multi-scale discriminators have 46.7\,M. Training uses AdamW ($\beta = (0.8, 0.99)$, weight decay 0.01), a learning rate of $2 \times 10^{-4}$ for generator and discriminator, batches of 32 utterances and bf16 precision on the same GPU. For the main 30-hour model the learning rate decays by 0.999875 per epoch of 243 steps, and training ran for 804k steps (74.9 GPU-hours). For the subsets we train for 200k steps and apply the same decay per step ($0.999875^{1/243}$), so that the learning rate at any step equals that of the main run; the 30-hour point of the data-size experiment is the 200k checkpoint of the main run. At inference the prior noise scale is 0.667 and the duration noise scale $\sdp$ is either 0.8, as in the original recipe, or 0 (deterministic durations).

\subsection{MMS-TTS}
As a public baseline we use the Uzbek MMS-TTS model \citep{pratap2024} (\nolinkurl{facebook/mms-tts-uzb-script_cyrillic}) without adaptation. It is a VITS model trained on other speakers that expects Cyrillic text and outputs 16\,kHz audio. We apply our normalizer, transliterate the Latin text to Cyrillic with a rule-based converter and lower-case it; all characters of the test set are in the model's vocabulary.

\section{Evaluation Protocol}\label{sec:eval}

\subsection{Objective metrics}
All systems synthesize the same 200 test sentences. Intelligibility is the CER and WER between the input text and the transcript of the synthesized speech produced by \nolinkurl{Kotib/uzbek_stt_v1} \citep{kotib}, a Whisper-medium model fine-tuned on about 1,600\,h of Uzbek. References and hypotheses are normalized identically (transliteration to Latin script, number verbalization, lower-casing, removal of punctuation and apostrophes), and error rates are computed at corpus level. We report 95\% confidence intervals from 2,000 bootstrap resamples of utterances and paired bootstrap intervals for differences between systems \citep{bisani2004}. Speaker similarity (SIM) is the cosine similarity of WavLM x-vectors \citep{chen2022wavlm} between the synthesis and the recording of the same sentence, predicted naturalness is UTMOS \citep{saeki2022}, and the real-time factor (RTF) is measured on the RTX 5090. Outputs are resampled to 16\,kHz for scoring. Unless stated otherwise, systems are compared at the final checkpoint; checkpoints are not selected on the test set.

\begin{table}[t]
\centering
\caption{Training configuration.}
\label{tab:config}
\begin{tabular}{lll}
\toprule
 & F5-TTS (fine-tuned) & VITS (from scratch) \\
\midrule
Initialization & Emilia checkpoint & random \\
Parameters & $\approx$336\,M & 36.3\,M + 46.7\,M disc. \\
Input & characters (2,545 vocab.) & characters (34 vocab.) \\
Output & 24\,kHz, 100 mel + Vocos & 22.05\,kHz waveform \\
Batch & 9,600 mel frames & 32 utterances \\
Learning rate & $10^{-5}$, warm-up + linear & $2 \times 10^{-4}$, exp.\ decay \\
Updates (subsets) & 227,200 & 200,000 \\
Updates (30\,h model) & 227,200 & 804,189 \\
Prompt at inference & 6--9\,s of the speaker & none \\
\bottomrule
\end{tabular}
\end{table}

\subsection{Synthesis without post-processing}
All VITS outputs are evaluated exactly as produced by the model. Section~\ref{sec:pitfall} shows why this matters: the default synthesis interface of the toolkit post-processes the waveform in a way that can remove most of a sentence.

\subsection{Listening test}
Thirty test sentences of 3--9\,s are drawn at random (seed 7), and each is synthesized by F5-TTS, VITS ($\sdp = 0$, 800k) and MMS-TTS; the original recording is the fourth condition. All 120 clips are loudness-normalized to $-23$\,LUFS \citep{itur2015}, converted to 24\,kHz mono and given random names. A Latin-square design assigns each sentence to one condition per listener group, so that each of four groups hears every sentence exactly once and every condition 7 or 8 times. A self-contained web page first asks the listener to transcribe 8 clips (2 per condition, at most two plays each) and then to rate 33 clips on a five-point scale of naturalness (1 = bad, 5 = excellent), including 3 repeated clips for a consistency check. A rating can be given only after the whole clip has been played. Listeners who are not adult native Uzbek speakers, or whose ratings of a repeated clip differ by more than 2 points, are excluded. MOS intervals are obtained by bootstrap over listeners. Because each listener rates every condition, pairwise differences are tested on per-listener mean ratings with the Wilcoxon signed-rank test and Bonferroni correction for the six comparisons; the Mann--Whitney $U$ test on individual ratings is reported as a check. The transcriptions yield a human CER and WER per condition.

\section{Results}\label{sec:results}

\subsection{Main comparison at 30 hours}\label{sec:main}
Table~\ref{tab:main} compares the final systems, and Table~\ref{tab:paired} gives the paired differences. Fine-tuned F5-TTS is the most intelligible system: its WER differs from that of the recordings by only 0.46 points, a difference that is not significant, while its CER is 0.39 points higher, with an interval that just excludes zero. VITS with deterministic durations is significantly less intelligible than the recordings, and its WER is 1.48 points higher than that of F5-TTS ([+0.36, +2.56]); the CER difference is not significant. MMS-TTS, applied without adaptation, has the highest error rates (CER 2.12\%, WER 11.05\%). Its WER is 3.84 points higher than that of F5-TTS and 2.35 points higher than that of VITS, both significant; its CER is significantly higher than that of F5-TTS, but not than that of VITS. Its low SIM is expected, as it speaks with a different voice.

\begin{table}[t]
\centering
\caption{Objective results on the 200 test sentences (Uzbek ASR). Brackets: 95\% bootstrap confidence intervals. SIM of the recordings is computed against the prompt, i.e.\ a different sentence of the same speaker.}
\label{tab:main}
\small
\begin{adjustbox}{max width=\textwidth}
\begin{tabular}{lccccc}
\toprule
System & CER (\%) & WER (\%) & SIM & UTMOS & RTF \\
\midrule
Recordings & 1.05 [0.77, 1.38] & 6.76 [5.33, 8.28] & 0.962 & 2.67 & -- \\
F5-TTS, fine-tuned (227.2k updates) & \textbf{1.44} [1.03, 1.93] & \textbf{7.22} [5.79, 8.89] & 0.975 & 1.93 & 0.051 \\
VITS, from scratch (800k steps), $\sdp = 0$ & 1.83 [1.45, 2.25] & 8.70 [7.17, 10.34] & 0.974 & 2.51 & 0.0027 \\
VITS, from scratch (800k steps), $\sdp = 0.8$ & 2.14 [1.75, 2.55] & 10.75 [9.07, 12.52] & 0.973 & 2.48 & 0.0027 \\
MMS-TTS (zero-shot, other speaker) & 2.12 [1.72, 2.56] & 11.05 [9.19, 13.12] & 0.584 & 3.37 & 0.004 \\
\bottomrule
\end{tabular}
\end{adjustbox}
\end{table}

\begin{table}[t]
\centering
\caption{Paired bootstrap differences in error rate (percentage points, 95\% CI). Bold: interval excludes zero.}
\label{tab:paired}
\begin{tabular}{lll}
\toprule
Comparison & $\Delta$CER & $\Delta$WER \\
\midrule
F5-TTS $-$ recordings & \textbf{+0.39} [+0.01, +0.86] & +0.46 [$-$0.41, +1.30] \\
VITS ($\sdp = 0$) $-$ recordings & \textbf{+0.77} [+0.49, +1.08] & \textbf{+1.94} [+0.99, +2.91] \\
VITS ($\sdp = 0$) $-$ F5-TTS & +0.39 [$-$0.10, +0.81] & \textbf{+1.48} [+0.36, +2.56] \\
VITS: $\sdp = 0.8$ $-$ $\sdp = 0$ & +0.31 [+0.00, +0.62] & \textbf{+2.05} [+1.04, +3.10] \\
MMS-TTS $-$ F5-TTS & \textbf{+0.68} [+0.20, +1.12] & \textbf{+3.84} [+2.24, +5.63] \\
MMS-TTS $-$ VITS ($\sdp = 0$) & +0.29 [$-$0.08, +0.68] & \textbf{+2.35} [+0.95, +3.92] \\
\bottomrule
\end{tabular}
\end{table}

UTMOS ranks the systems in almost the opposite order: MMS-TTS obtains 3.37, above the recordings (2.67), and F5-TTS obtains the lowest value (1.93). Because UTMOS was trained mainly on English and favours the clean, band-limited MMS output, we do not use it to rank the systems; the listening test (Section~\ref{sec:mos}) addresses naturalness directly. VITS synthesizes 19 times faster than F5-TTS (RTF 0.0027 versus 0.051).

\subsection{Effect of data size}\label{sec:datasize}
\begin{figure}[t]
  \centering
  \includegraphics[width=0.9\textwidth]{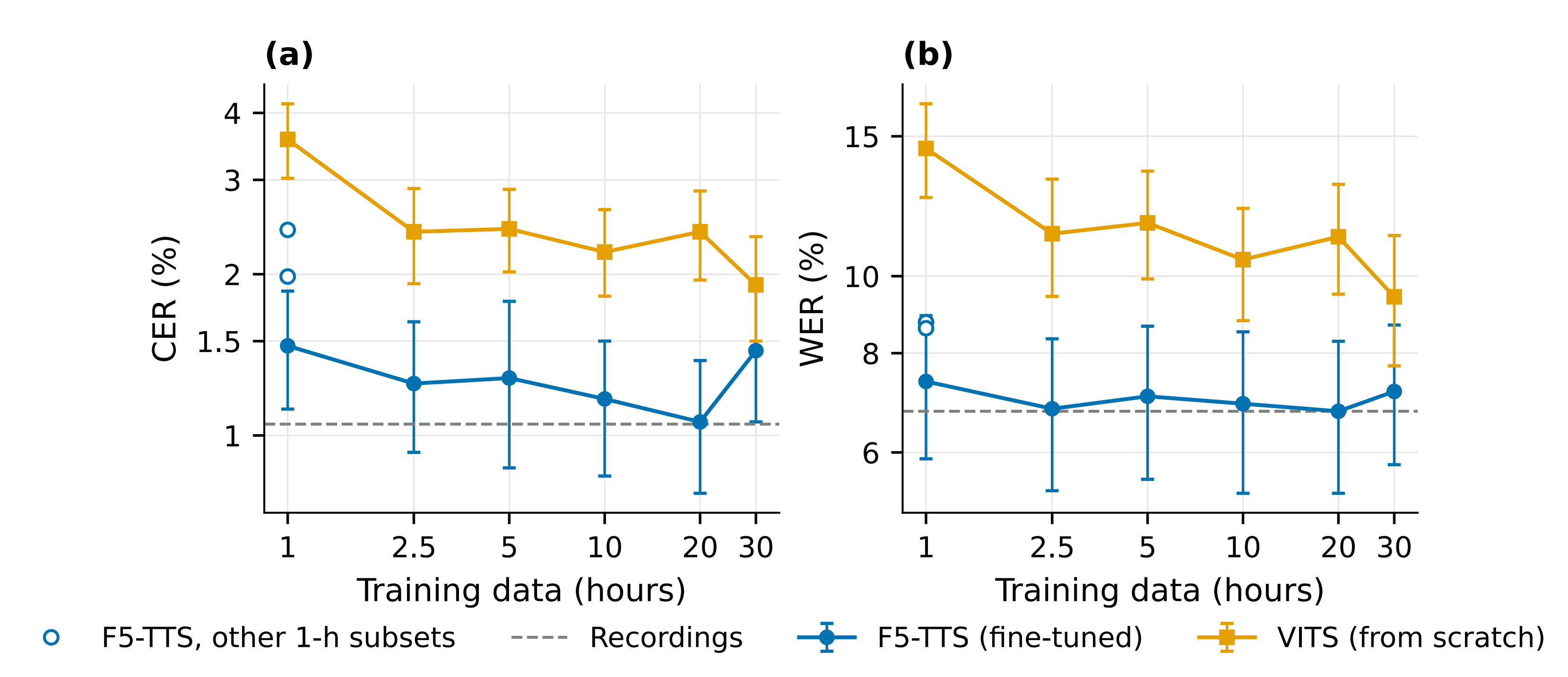}
  \caption{Error rates versus training data at 200k updates: (a) CER, (b) WER. Error bars: 95\% bootstrap intervals; open circles: F5-TTS on two further random one-hour subsets (Table~\ref{tab:seeds}); dashed line: original recordings. Both axes are logarithmic.}
  \label{fig:datasize}
\end{figure}

\Fig{fig:datasize} and Table~\ref{tab:datasize} show the error rates at 200k updates for each subset. Fine-tuned F5-TTS depends little on the amount of data: on the first set of subsets its CER ranges from 1.06\% to 1.47\% and its WER from 6.76\% to 7.37\% between 1 and 30 hours, and all intervals overlap. VITS is clearly worse with one hour (CER 3.57\%, WER 14.48\%), improves to about 2.2--2.4\% CER between 2.5 and 20 hours and reaches 1.91\% with 30 hours. The difference between the systems shrinks with more data, from 7.1 WER points at one hour to 2.3 points at 30 hours, but its interval excludes zero at every size (Table~\ref{tab:datasize}).

Because every size was trained on a single random subset, we repeated the one-hour condition for F5-TTS on two further random subsets (seeds 1 and 2) with identical settings (Table~\ref{tab:seeds}). The first subset turned out to be the most favourable one: the other two give CERs of 2.42\% and 1.98\% and WERs of 8.75\% and 8.60\%, and the CER intervals of the first and second subsets do not overlap. Averaged over the three subsets, one hour yields a CER of 1.96 $\pm$ 0.48\% and a WER of 8.24 $\pm$ 0.76\% (mean $\pm$ SD), compared with 1.44\% and 7.16\% for 30 hours. Even the least favourable one-hour subset remains far more intelligible than VITS trained on the same amount of data (WER 14.48\%) and than MMS-TTS (11.05\%). The subset-to-subset variation is of the same order as the differences between the F5-TTS models trained on 2.5 to 30 hours, so the ordering among these sizes should not be over-interpreted.

\begin{table}[t]
\centering
\caption{One-hour models trained on three independent random subsets (200k updates). Brackets: 95\% bootstrap intervals.}
\label{tab:seeds}
\begin{tabular}{llcc}
\toprule
Model & Subset & CER (\%) & WER (\%) \\
\midrule
F5-TTS & seed 0 & 1.47 [1.12, 1.86] & 7.37 [5.89, 8.92] \\
F5-TTS & seed 1 & 2.42 [1.77, 3.14] & 8.75 [7.21, 10.47] \\
F5-TTS & seed 2 & 1.98 [1.50, 2.53] & 8.60 [7.14, 10.21] \\
F5-TTS & mean $\pm$ SD & 1.96 $\pm$ 0.48 & 8.24 $\pm$ 0.76 \\
\midrule
VITS & seed 0 & 3.57 [3.01, 4.20] & 14.48 [12.49, 16.50] \\
F5-TTS, 30\,h & full set & 1.44 [1.06, 1.87] & 7.16 [5.79, 8.68] \\
\bottomrule
\end{tabular}
\end{table}

\begin{table}[t]
\centering
\caption{Error rates (\%) versus training data at 200k updates; brackets: 95\% bootstrap intervals. $\Delta$WER is the paired difference VITS $-$ F5-TTS. VITS uses $\sdp = 0$. SIM: 0.968--0.976 for all models.}
\label{tab:datasize}
\footnotesize
\setlength{\tabcolsep}{3.5pt}
\begin{adjustbox}{max width=\textwidth}
\begin{tabular}{rcccccc}
\toprule
Hours & F5-TTS CER & F5-TTS WER & VITS CER & VITS WER & $\Delta$WER & UTMOS (F5 / VITS) \\
\midrule
1 & 1.47 [1.12, 1.86] & 7.37 [5.89, 8.92] & 3.57 [3.02, 4.16] & 14.48 [12.56, 16.48] & +7.11 [+5.61, +8.69] & 2.13 / 2.59 \\
2.5 & 1.25 [0.93, 1.63] & 6.81 [5.37, 8.34] & 2.40 [1.92, 2.89] & 11.31 [9.43, 13.25] & +4.50 [+3.26, +5.82] & 2.11 / 2.71 \\
5 & 1.28 [0.87, 1.78] & 7.06 [5.55, 8.65] & 2.43 [2.02, 2.88] & 11.67 [9.92, 13.56] & +4.61 [+3.32, +5.90] & 2.02 / 2.61 \\
10 & 1.17 [0.84, 1.50] & 6.91 [5.33, 8.51] & 2.20 [1.82, 2.64] & 10.49 [8.79, 12.17] & +3.58 [+2.57, +4.74] & 2.02 / 2.59 \\
20 & 1.06 [0.78, 1.38] & 6.76 [5.33, 8.28] & 2.40 [1.95, 2.86] & 11.21 [9.49, 13.05] & +4.45 [+3.25, +5.74] & 1.98 / 2.62 \\
30 & 1.44 [1.06, 1.87] & 7.16 [5.79, 8.68] & 1.91 [1.50, 2.35] & 9.42 [7.71, 11.25] & +2.25 [+1.11, +3.41] & 1.98 / 2.54 \\
\bottomrule
\end{tabular}
\end{adjustbox}
\end{table}

\begin{figure}[t]
  \centering
  \includegraphics[width=0.78\textwidth]{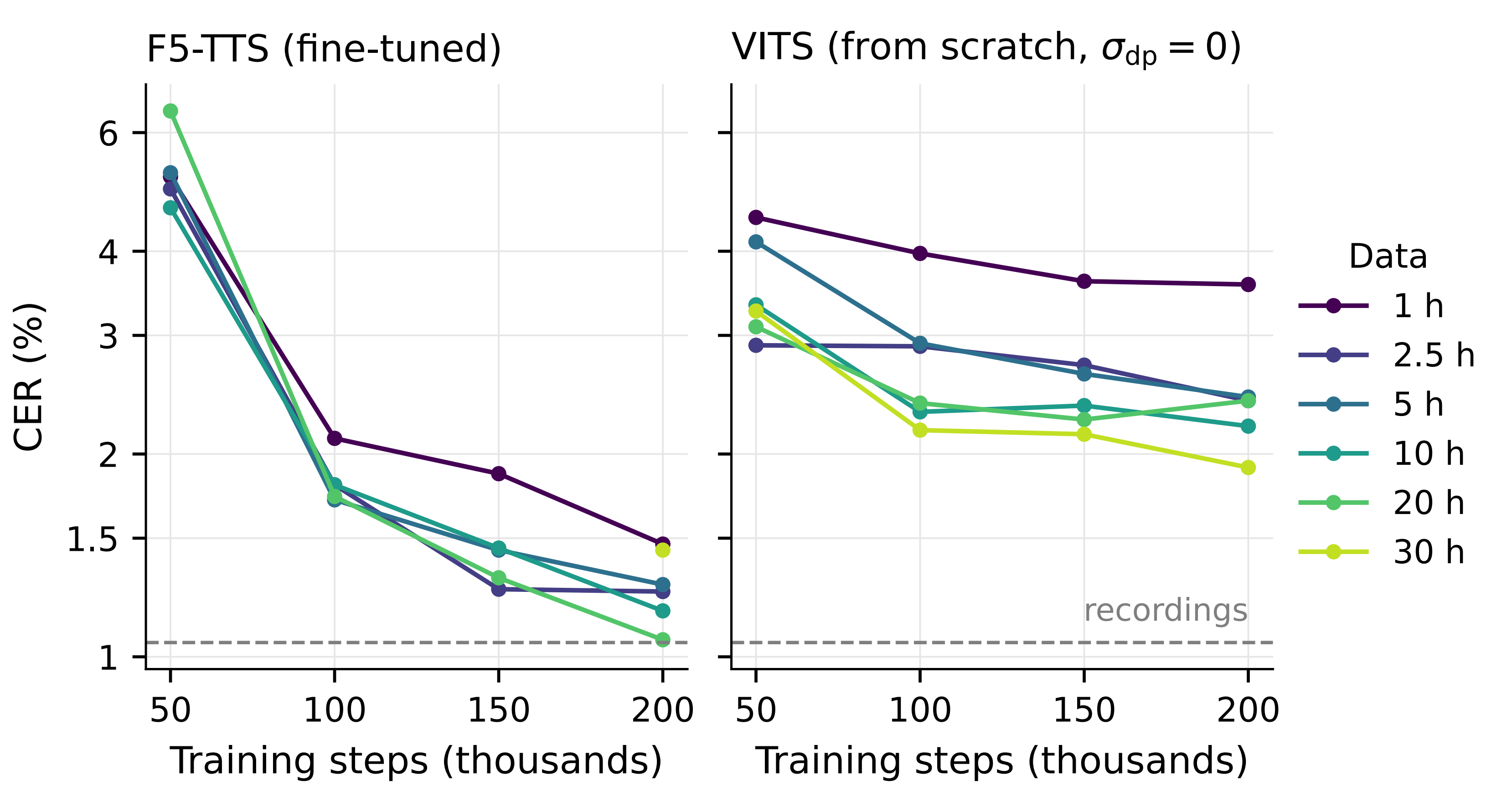}
  \caption{CER versus training steps for each data size. For the 30-hour F5-TTS model only the 200k checkpoint was evaluated. Dashed line: original recordings.}
  \label{fig:steps}
\end{figure}

\Fig{fig:steps} shows how intelligibility develops with training. For F5-TTS the curves of all subsets nearly coincide: CER is about 5\% at 50k updates and about 1.8\% at 100k, independently of the amount of data. The number of updates, not the number of hours, determines the result in this range. Only the one-hour model lags slightly at 100k and 150k updates, and it still improves until the end of training, although it has then seen every utterance several thousand times. For VITS the curves are ordered by data size from the start, and the one-hour model stays well above the others.

\begin{table}[t]
\centering
\caption{VITS (30\,h) CER / WER (\%) for different duration noise scales $\sdp$.}
\label{tab:dp}
\begin{tabular}{lccc}
\toprule
Steps & $\sdp = 0.8$ & $\sdp = 0.4$ & $\sdp = 0$ \\
\midrule
200k & 2.51 / 11.77 & 2.14 / 10.29 & 1.91 / 9.42 \\
400k & 2.17 / 10.59 & 1.85 / 9.78 & 1.92 / 8.96 \\
650k & 1.99 / 9.78 & 1.84 / 9.42 & 1.66 / 8.34 \\
800k & 2.14 / 10.75 & 1.86 / 9.47 & 1.83 / 8.70 \\
\bottomrule
\end{tabular}
\end{table}

\subsection{Duration noise in VITS}
Table~\ref{tab:dp} evaluates four checkpoints of the main VITS model with three duration noise scales. Deterministic durations ($\sdp = 0$) give the lowest WER at every checkpoint, and at 800k steps they reduce the WER by 2.05 points compared with the original setting of 0.8 (Table~\ref{tab:paired}). Intelligibility changes little after 400k steps.

\subsection{An evaluation pitfall: silent truncation}\label{sec:pitfall}
Our first evaluation of the subsets produced implausible VITS results: the 20-hour model reached 28.62\% CER at 200k steps, worse than the one-hour model, and error rates jumped between neighbouring checkpoints. The same kind of fluctuation appeared in our earlier evaluation of the 30-hour model \citep{khujayarov2026}, where we attributed it to catastrophic failures of stochastic duration sampling. A closer look showed that the affected outputs were not failures of the model.

The synthesis interface of Coqui TTS (\texttt{Synthesizer.tts}) post-processes every output when the audio configuration enables \texttt{do\_trim\_silence}, which is also the setting used to trim silence from the training data. It searches the waveform with a 0.8\,s window and a 0.2\,s hop and cuts it at the first window whose maximum sample value falls below the trimming threshold ($-45$\,dB in our configuration), and it then appends 10,000 zero samples. The procedure was designed to remove trailing silence, but when the model produces a pause longer than about 0.8\,s inside a sentence, everything after the pause is discarded. The ASR model then transcribes a fragment, or hallucinates text on near-silence, and a single sentence can contribute hundreds of character errors.

\begin{table}[t]
\centering
\caption{Effect of the toolkit's silence trimming on VITS error rates (\%). Cut: truncated outputs among 200.}
\label{tab:trim}
\small
\begin{tabular}{llccc}
\toprule
Model & $\sdp$ & Cut & Trimmed (CER / WER) & Full (CER / WER) \\
\midrule
1\,h, 200k & 0 & 3 & 6.94 / 18.22 & 3.57 / 14.48 \\
5\,h, 200k & 0 & 2 & 4.76 / 13.87 & 2.43 / 11.67 \\
20\,h, 200k & 0 & 25 & 28.62 / 52.46 & 2.40 / 11.21 \\
30\,h, 800k & 0.8 & 4 & 3.64 / 14.23 & 2.14 / 10.75 \\
30\,h, 800k & 0 & 0 & 1.83 / 8.70 & 1.83 / 8.70 \\
\bottomrule
\end{tabular}
\end{table}

The truncation leaves a fingerprint: a VITS output is a whole number of 256-sample frames, whereas a truncated output has a length of $k \cdot 4{,}410$ samples plus the padding. With this test we found 123 truncated outputs among the 9,200 VITS syntheses of our first evaluations (1.3\%, in 46 checkpoint evaluations); all other outputs had natural lengths. In 53 cases the pause started within 0.2\,s of the beginning, so only 0.4\,s of audio remained; the median retained duration was 1.0\,s, or 11\% of the length of the recording. We re-ran all VITS evaluations without this post-processing: none of the 7,200 new outputs has a truncated length. Table~\ref{tab:trim} shows the effect. It is negligible for most checkpoints, but it dominates the error rate of the affected ones: for the 20-hour model, 25 of 200 sentences had been cut, and CER drops from 28.62\% to 2.40\%. Without the truncation, the VITS learning curves in \Fig{fig:steps} are smooth, and at 800k steps the difference between $\sdp = 0.8$ and $\sdp = 0$ shrinks from 5.5 to 2.1 WER points.

The long pauses themselves are a genuine property of the model, but they are rare and affect intelligibility far less than the truncation suggested. We recommend that TTS evaluations disable all post-processing of the synthesized waveform, or at least report it, and that they check the lengths of the generated audio. F5-TTS and MMS-TTS were synthesized through their own interfaces and are not affected.

\subsection{Language-specific error analysis}\label{sec:letters}
The main evaluation removes apostrophes before scoring, as the recognizer writes them inconsistently, so that confusions such as \emph{o‘}/\emph{o} do not count as errors. To examine Uzbek-specific letters, we convert references and ASR transcripts to the new alphabet (Section~\ref{sec:uzbek}), where each of the four affected phonemes is one character, align them at word and character level and group the reference words into four categories: words with \emph{ö} or \emph{ğ}, words with \emph{ş} or \emph{ç}, proper nouns (capitalized words not at the start of a sentence) and all other words. Table~\ref{tab:letters} gives the word accuracy per category and the error rate of seven characteristic letters.

Three observations stand out. First, proper nouns are by far the hardest category for every system and also for the recordings (about 71\% word accuracy against 95\% for other words): most errors concern the recognizer's spelling of foreign names, not the synthesis. Second, the Uzbek-specific letters are reproduced almost perfectly by F5-TTS, whose error rate stays below 1.5\% for all seven letters; VITS makes slightly more errors on \emph{ö} and \emph{h}. MMS-TTS stands out with errors on \emph{ğ} (7.7\%), \emph{h} (3.0\%) and \emph{x} (2.3\%), the uvular and glottal fricatives \textipa{[K]}, \textipa{[X]} and \textipa{[h]} that Russian lacks, which suggests that its Cyrillic-trained model renders them less distinctly. Third, the most frequent character confusions are the same for all systems including the recordings: insertions of \emph{y} and deletions of \emph{i}, which come from the older spellings \emph{erda}, \emph{etishi} in the references against the current \emph{yerda}, \emph{yetishi} in the recognizer's output (Section~\ref{sec:uzbek}). Such orthographic variation inflates absolute error rates but not the differences between systems.

\begin{table}[t]
\centering
\caption{Word accuracy (\%) by word category and character error rate (\%) of Uzbek-specific letters on the 200 test sentences (Uzbek ASR; new-alphabet transcription). Number of reference words: 246, 303, 195 and 1210.}
\label{tab:letters}
\begin{tabular}{lcccc}
\toprule
System & with \emph{ö}/\emph{ğ} & with \emph{ş}/\emph{ç} & proper nouns & other words \\
\midrule
Recordings & 99.6 & 98.0 & 71.3 & 94.8 \\
F5-TTS & 99.6 & 97.7 & 72.3 & 94.9 \\
VITS & 98.0 & 96.0 & 69.2 & 93.1 \\
MMS-TTS & 95.5 & 96.4 & 64.1 & 91.3 \\
\bottomrule
\end{tabular}

\medskip
\begin{tabular}{lccccccc}
\toprule
System & \emph{ö} & \emph{ğ} & \emph{ş} & \emph{ç} & \emph{q} & \emph{x} & \emph{h} \\
\midrule
Recordings & 0.0 & 0.0 & 0.0 & 0.0 & 0.0 & 0.0 & 0.0 \\
F5-TTS & 0.4 & 0.0 & 0.0 & 1.3 & 0.0 & 1.2 & 0.0 \\
VITS & 1.6 & 0.0 & 0.0 & 0.7 & 0.9 & 0.0 & 1.2 \\
MMS-TTS & 1.2 & 7.7 & 0.4 & 1.3 & 1.8 & 2.3 & 3.0 \\
\bottomrule
\end{tabular}
\end{table}

\subsection{Listening test}\label{sec:mos}
Twenty volunteers took part, five per listener group: students and staff of the Tashkent University of Information Technologies (aged 19--37, median 20). All participants gave informed consent before the test, took part voluntarily, and are reported only in aggregate. One listener was excluded because their two ratings of a repeated clip differed by 3 points, leaving 19 listeners (12 with headphones) and 570 ratings. One listener wrote comments instead of transcriptions, which were discarded; four listeners had also transcribed the sentence used for the initial volume check, which we removed from their first transcription.

Table~\ref{tab:mos} gives the results and Table~\ref{tab:mospairs} the pairwise tests. The recordings obtain a MOS of 4.08, and all three systems are rated lower: F5-TTS 3.62, VITS 3.65 and MMS-TTS 3.78. In the Wilcoxon signed-rank test on the listener means, the recordings are rated higher than F5-TTS ($W = 2$, $z = 3.74$, $n = 19$, $p_{\mathrm{Bonf}} = 0.001$; 18 of 19 listeners) and VITS ($W = 9$, $z = 3.33$, $n = 18$ non-zero differences, $p_{\mathrm{Bonf}} = 0.005$; 17 of 19 listeners), whereas the difference to MMS-TTS is not significant after correction ($W = 46$, $z = 1.97$, $n = 19$, $p_{\mathrm{Bonf}} = 0.30$). None of the three differences between the systems is significant ($|z| \leq 1.11$, $p_{\mathrm{Bonf}} = 1.0$ each), and the Mann--Whitney test on the individual ratings leads to the same conclusions (e.g.\ recordings versus F5-TTS: $U = 12{,}799$, $n_1 = n_2 = 143$, $z = 3.85$, $p_{\mathrm{Bonf}} = 0.001$). The intelligibility advantage of F5-TTS measured by ASR (Section~\ref{sec:main}) therefore does not translate into a higher naturalness rating.

\begin{table}[t]
\centering
\caption{Listening test: 19 native listeners, 30 sentences, Latin-square design. MOS of naturalness (1--5) with 95\% bootstrap intervals over listeners, and UTMOS on the 200 test sentences for comparison.}
\label{tab:mos}
\begin{tabular}{lcccc}
\toprule
System & Ratings & MOS [95\% CI] & $\Delta$ to rec. & UTMOS \\
\midrule
Recordings & 143 & 4.08 [3.82, 4.35] & -- & 2.67 \\
F5-TTS & 143 & 3.62 [3.34, 3.91] & $-0.44^{*}$ & 1.93 \\
VITS ($\sdp = 0$) & 142 & 3.65 [3.35, 3.94] & $-0.45^{*}$ & 2.51 \\
MMS-TTS & 142 & 3.78 [3.55, 4.03] & $-0.29$ & 3.37 \\
\bottomrule
\multicolumn{5}{l}{\footnotesize $^{*}$ Wilcoxon signed-rank on listener means, $p_{\mathrm{Bonf}} < 0.01$.}
\end{tabular}
\end{table}

\begin{table}[t]
\centering
\caption{Pairwise tests of the listening test. Wilcoxon signed-rank test on per-listener mean ratings ($n$: listeners with a non-zero difference) and Mann--Whitney $U$ test on individual ratings ($n_1/n_2$: numbers of ratings); $z$ from the normal approximation; Bonferroni correction for six comparisons. $\Delta$MOS: mean of the per-listener differences.}
\label{tab:mospairs}
\small
\setlength{\tabcolsep}{4pt}
\begin{adjustbox}{max width=\textwidth}
\begin{tabular}{lccccccccc}
\toprule
 & & \multicolumn{4}{c}{Wilcoxon (listener means)} & \multicolumn{4}{c}{Mann--Whitney (ratings)} \\
\cmidrule(lr){3-6}\cmidrule(lr){7-10}
Comparison & $\Delta$MOS & $W$ & $n$ & $z$ & $p_{\mathrm{Bonf}}$ & $U$ & $n_1/n_2$ & $z$ & $p_{\mathrm{Bonf}}$ \\
\midrule
Recordings $-$ F5-TTS & +0.44 & 2 & 19 & +3.74 & 0.001 & 12799 & 143/143 & +3.85 & 0.001 \\
Recordings $-$ VITS & +0.45 & 9 & 18 & +3.33 & 0.005 & 12472 & 143/142 & +3.49 & 0.003 \\
Recordings $-$ MMS-TTS & +0.29 & 46 & 19 & +1.97 & 0.296 & 11420 & 143/142 & +1.91 & 0.337 \\
F5-TTS $-$ VITS & +0.01 & 93.5 & 19 & +0.06 & 1.000 & 10000 & 143/142 & $-$0.23 & 1.000 \\
F5-TTS $-$ MMS-TTS & $-$0.15 & 60 & 18 & $-$1.11 & 1.000 & 9095 & 143/142 & $-$1.58 & 0.687 \\
VITS $-$ MMS-TTS & $-$0.16 & 74 & 19 & $-$0.85 & 1.000 & 9240 & 142/142 & $-$1.26 & 1.000 \\
\bottomrule
\end{tabular}
\end{adjustbox}
\end{table}

UTMOS ranks the three systems in the same order as the listeners (MMS-TTS, VITS, F5-TTS), but it spreads them over 1.4 points, whereas the listeners' ratings span 0.16 points and do not differ significantly; it also rates MMS-TTS above the recordings, which the listeners do not. A predicted MOS should therefore not be used to rank Uzbek TTS systems without a listening test.

The listeners who used headphones rated the three systems almost identically (F5-TTS 3.67, VITS 3.66, MMS-TTS 3.65; recordings 4.20), whereas the seven listeners without headphones rated MMS-TTS highest (4.05, against 3.58 and 3.59). A plausible explanation is that the artifacts of the 16\,kHz MMS output are less audible over loudspeakers, but the subgroup is too small for a firm conclusion.

The listeners' transcriptions yield human CERs of 10.8\%, 7.6\%, 10.2\% and 14.0\% for the recordings, F5-TTS, VITS and MMS-TTS. These values should not be used to compare the conditions: with 8 transcribed clips per listener, each condition was transcribed on a different set of sentences (only 9 of 22 sentences were transcribed for more than one condition), and most errors concern the spelling of foreign names such as \emph{Berdimuhamedov} or \emph{Liz Trass}. The ASR-based error rates on 200 sentences remain our measure of intelligibility.

\subsection{Computational cost}\label{sec:cost}
An equal number of updates does not mean equal computation: the two systems differ in size, batch composition and training objective. Table~\ref{tab:cost} therefore reports the measured cost on our single RTX 5090. GPU time is taken from the training logs, excluding interruptions longer than 10 minutes, and includes the periodic evaluation during training; peak memory and FLOPs are measured over 300 and 20 training updates of the 30-hour configuration with the PyTorch memory statistics and \texttt{FlopCounterMode} (forward and backward passes, for VITS including the discriminator update).

\begin{table}[t]
\centering
\caption{Computational cost on one NVIDIA RTX 5090 (bf16). GPU time: per training run, mean and range over the six subsets of 1--30\,h (including the two repeated one-hour subsets, F5-TTS ranges from 12.5 to 13.0\,h). Memory: peak allocated and reserved by the PyTorch allocator. FLOPs: measured per update (mean of 20 updates) times the number of updates; for pre-training, the measured FLOPs per frame times the published configuration. Synthesis: time per second of generated audio and median time per test sentence (200 sentences, batch size 1).}
\label{tab:cost}
\footnotesize
\setlength{\tabcolsep}{3.5pt}
\begin{adjustbox}{max width=\textwidth}
\begin{tabular}{lrcccccc}
\toprule
 & & GPU time & & Peak memory (GB): & Training & Synthesis (ms): \\
 & Updates & (h) & s/update & alloc.\ / reserved & FLOPs & per s / per sentence \\
\midrule
F5-TTS, fine-tuning & 227,200 & 12.6 (12.5--12.8) & 0.20 & 16.6 / 17.8 & $3.5 \times 10^{18}$ & 50.9 / 539 \\
VITS, from scratch (subsets) & 200,000 & 18.7 (17.8--19.8) & 0.34 & 11.6 / 27.9 & $1.9 \times 10^{18}$ & 2.7 / 26 \\
VITS, from scratch (30\,h, main) & 804,189 & 74.9 & 0.34 & 11.6 / 27.9 & $7.7 \times 10^{18}$ & 2.7 / 26 \\
F5-TTS pre-training (its authors, 8 GPUs) & 1,250,000 & -- & -- & -- & $6.6 \times 10^{20}$ & -- \\
MMS-TTS (public, not trained here) & -- & -- & -- & -- & -- & 4.0 / 24 \\
\bottomrule
\end{tabular}
\end{adjustbox}
\end{table}

A F5-TTS update takes 0.20\,s and a VITS step 0.32--0.36\,s, because each VITS step updates both the generator and the discriminators and the per-epoch overhead grows as the subsets, and hence the epochs, become smaller. With the budgets of the data-size experiment, fine-tuning F5-TTS on one subset therefore costs 12.6 GPU-hours (12.5--13.0 across all eight runs, including the repeated one-hour subsets) and training VITS to 200k steps 18.7 GPU-hours (17.8--19.8); the main VITS model took 74.9 GPU-hours, about six times the cost of fine-tuning F5-TTS. Counted in FLOPs the picture differs: an F5-TTS update performs $1.5 \times 10^{13}$ FLOPs and a VITS step $9.5 \times 10^{12}$, so a fine-tuning run ($3.5 \times 10^{18}$) costs 1.8 times as much computation as a VITS subset run ($1.9 \times 10^{18}$) and half as much as the main VITS model ($7.7 \times 10^{18}$). F5-TTS is nevertheless faster per update because its large matrix products use the GPU far better (about 77 versus 28 TFLOP/s) than the convolutions and the adversarial training of VITS. At peak, fine-tuning F5-TTS allocates 16.6\,GB of GPU memory and training VITS 11.6\,GB, so both would fit on a 24-GB card; with its variable batch shapes, VITS made the PyTorch caching allocator reserve 27.9\,GB. This comparison omits the pre-training of F5-TTS, which its authors carried out once on eight GPUs for 1.25\,M updates of 307,200 frames each \citep{chen2024f5}. Scaled by the measured FLOPs per frame, it amounts to about $6.6 \times 10^{20}$ FLOPs, roughly 190 times one fine-tuning run and 86 times the main VITS model. For a developer who reuses the public checkpoint this is a sunk cost, but it is the price of the data efficiency reported above. At inference the order reverses: F5-TTS needs 32 evaluations of the 336\,M-parameter transformer per utterance and spends 50.9\,ms per second of audio, whereas VITS needs 2.7\,ms; the median time to synthesize one test sentence is 539\,ms versus 26\,ms. Training all models of this study took about 274 GPU-hours.

\section{Discussion}\label{sec:discussion}

\subsection{Why little data suffices for F5-TTS}
The pre-trained F5-TTS model already produces fluent speech and imitates the prompt speaker, but it reads Uzbek text largely unintelligibly before adaptation (CER 16.25\% in our earlier evaluation \citep{khujayarov2026}). Fine-tuning must therefore teach mainly the mapping from Uzbek characters to sounds. Uzbek Latin orthography is close to phonemic, and most of its letters also occur in the English part of the pre-training data, so this mapping is learned from little data; the acoustic and prosodic knowledge comes from pre-training. VITS has to learn alignment, pronunciation and waveform generation from the target speaker alone, which explains its stronger dependence on data size. With 2.5 hours it already reaches a usable level, and its error rate improves only slowly up to 20 hours.

\subsection{Implications of the 2026 alphabet reform}
Because both systems operate on characters, the alphabet reform does not require retraining: a deterministic converter that maps the old Latin, the new Latin and the Cyrillic script to a single internal representation is sufficient. We use the new alphabet as this internal representation, since it writes each of the four affected phonemes with one character and removes the \emph{sh}/\emph{s’h} ambiguity; the conversion is exact apart from loanwords with the Cyrillic letters \emph{tse} and \emph{ye}, which follow context rules. The converter and its tests are part of the released code. A model trained on old-Latin transcripts can thus serve new-alphabet input, and a corpus can be converted to the new alphabet before training.

\subsection{Practical recommendations}
For a new Uzbek voice, one hour of clean read speech is enough to fine-tune F5-TTS to within about one WER point of the 30-hour model. The result depends on which hour is recorded, however, so more data mainly buys robustness, and the selection of recordings for a small corpus deserves care. If inference cost matters more than the last WER point, VITS trained from scratch on at least 2.5 hours with deterministic durations is a reasonable alternative: it synthesizes 19 times faster and needs no prompt, although with the same update budget it takes about 1.5 times as much GPU time to train (Section~\ref{sec:cost}). In both cases the update budget should be kept constant rather than the number of epochs, and the evaluation should use a recognizer trained for Uzbek and the unmodified model output.

\subsection{Limitations}
(i) All experiments use one female speaker and read speech; the conclusions may not transfer to other voices or to spontaneous speech. (ii) The test sentences come from the same corpus as the training data. (iii) The training data of the Uzbek ASR model are not fully documented; if they include FeruzaSpeech, absolute error rates may be underestimated, although comparisons between our systems are less affected. (iv) Only the one-hour condition of F5-TTS was repeated on three random subsets; the other sizes, and all VITS models, were trained once on a single subset with a single training seed, so their variance is not estimated. (v) The subsets were trained for a fixed budget of 200k--227k updates; longer training could favour the larger subsets, as the main VITS run suggests. (vi) The VITS hyperparameters follow the original recipe and were not tuned for Uzbek. (vii) The listening test is small (19 listeners, median age 20) and was carried out without supervision, so the listening conditions, in particular the use of headphones, varied; its transcription part is too small to compare the conditions. (viii) The F5-TTS weights are licensed for non-commercial use, and the models trained here are research artifacts.

\section{Conclusion}\label{sec:conclusion}
We measured how much single-speaker data Uzbek TTS needs with two contrasting approaches trained on nested subsets of 1 to 30 hours with a fixed update budget. With one hour, fine-tuned F5-TTS comes within about one WER point of its 30-hour result (mean of three random subsets), whereas VITS trained from scratch needs at least 2.5 hours and remains significantly less intelligible at every size, although it synthesizes 19 times faster. F5-TTS at every size and VITS with 30 hours are more intelligible than the public MMS-TTS model. We also found that the default silence trimming of a popular TTS toolkit truncates sentences at long pauses and can inflate error rates more than tenfold; disabling it removed the apparent instability of VITS. In a listening test, native speakers rated F5-TTS, VITS and MMS-TTS as equally natural and all of them below the recordings, so the clear intelligibility advantage of fine-tuning is not matched by a gain in naturalness, and a predicted MOS overstates the differences. Future work will extend the study to several speakers and spontaneous speech, estimate the variance across subsets, and evaluate prosody in longer texts.

\section*{Acknowledgments}
We thank the volunteers who took part in the listening test.


\end{document}